\documentclass[aps, prd, reprint, showpacs, superscriptaddress, twocolumn, nofootinbib, amsmath]{revtex4-2}    

\usepackage{graphicx}
\usepackage{dcolumn}
\usepackage{bm}
\usepackage{natbib}
\usepackage{amsmath}
\usepackage{amssymb}
\usepackage{siunitx}
\usepackage [autostyle, english = american]{csquotes}
\MakeOuterQuote{"}
\usepackage{lipsum}
\usepackage{babel}
\usepackage{appendix}
\usepackage{xcolor}
\usepackage{bbold}
\usepackage{braket}
\usepackage[table]{xcolor}

\begin{document}
\title{Self-Consistently Solving the Quantum Kinetic Equation for a Hot, Dense, Homogeneous, and Isotropic Neutrino Gas}
\author{Lila Fowler}
\affiliation{Department of Physics and Biophysics, University of San Diego, San Diego, CA 92110}

\author{Macie M.\ Medes}
\affiliation{Department of Physics and Biophysics, University of San Diego, San Diego, CA 92110}

\author{Emma L.\ Horner}
\affiliation{Department of Physics and Biophysics, University of San Diego, San Diego, CA 92110}

\author{Chad T.\ Kishimoto}
\email{ckishimoto@sandiego.edu}
\affiliation{Department of Physics and Biophysics, University of San Diego, San Diego, CA 92110}

\date{\today}

\begin{abstract}
In a hot and dense neutrino gas, the evolution of neutrino states is influenced by the coherent growth of quantum phase as well as the concomitant scattering-induced destruction of phase and redistribution in energy space. This quantum kinetic evolution is driven by neutrino-neutrino and neutrino-antineutrino interactions, which result in intriguing non-linear phenomena. In this paper, we introduce self-consistent solutions to the Quantum Kinetic Equation, which is a quantum master equation for the evolution of a distribution of neutrinos, and we assess our numerical methods. We present the evolution of initially out-of-equilibrium neutrino distributions, with zero neutrino-antineutrino asymmetry, and discuss the synchronized flavor oscillations in a purely coherent solution, the path to equilibrium in a purely kinetic solution, and how the quantum kinetic evolution of the neutrinos relates to these behaviors and emergent behavior from the interplay of both.
\end{abstract}

\maketitle

\section{Introduction}

Neutrinos are particularly interesting because of their unique behavior of flavor oscillations. 
Neutrino flavor oscillations are the result of the difference between their mass and flavor eigenstates, so the discovery of these oscillations led to the implication that neutrinos have nonzero masses.
Experiments that detect neutrinos created by fusion reactions in the sun, cosmic rays impacting the atmosphere, nuclear fission reactors, and particle accelerators have produced measurements of the neutrino's mass---more specifically the difference in the squares of their mass eigenvalues---as well as the matrix elements of the unitary transformation that relate the mass and flavor eigenstates \cite{pdg}.

Neutrinos play a fundamental role in many essential processes in astrophysics, from the earliest epochs of the universe to the events we observe today. 
In the early universe, neutrinos impact the neutron-to-proton ratio during Big Bang Nucleosynthesis, which produces the first elements. The effect of the subsequent neutrino evolution is imprinted on the Cosmic Microwave Background, and the influence of neutrino mass can be inferred through their impact on the formation of large scale structure.
During the formation of compact objects and in their mergers, neutrinos play an important role in transporting energy, entropy, and electron lepton number, which shape the nucleosynthesis that occurs in these environments.
Each of these hot and dense environments is characterized by the fact that the electromagnetic sector has attained local thermodynamic equilibrium, so the neutrino sector provides a crucial avenue for out-of-equilibrium effects to propagate.
It is, thus, important to accurately capture the flavor evolution of neutrinos in these environments.

The Quantum Kinetic Equation (QKE) is a quantum master equation for the evolution of neutrinos, where their coherent evolution of phase (quantum) and decoherent evolution induced by collisions (kinetic) are self-consistently evaluated \cite{sr93, mt94, vfc14, cfv15}. 
Accurately capturing the flavor evolution of a neutrino population requires solving the QKE, which is a computationally expensive task because the kinetic term introduces a multi-dimensional integral over the neutrino spectrum while the quantum term induces oscillations on a relatively rapid time scale.

In a supernova, the protoneutron star emits prodigious fluxes of neutrinos which exhibit an array of fascinating collective phenomena as neutrinos stream out through the infalling star (see, {\it e.g.}, \cite{dfq10, chir16, ts21, rs22, volpe24, jrw25} and references therein).
The hot and dense early universe is homogeneous and isotropic, which reduces the complexity of the computational problem by reducing its phase space. However, the neutrino oscillation time scale is orders of magnitude smaller than the universal expansion time scale. As a result, it becomes prohibitively computationally expensive to self-consistently solve the QKE in the early universe. 

There are a number of approaches to drastically reduce this computational cost, for example, approximating some collision terms or using damping approximations for off-diagonal terms \cite{dhpprs02, man05, dp16, johns16, gdp19, ay20}, using effective equilibrium spectra \cite{esc19, esc20}, or averaging over oscillations \cite{fpv20, fp22, fp24}.
In this paper, we take a different tack: we look to produce high fidelity solutions to the QKE as we follow an initially out-of-equilibrium neutrino distribution and follow its quantum kinetic behavior toward equilibrium. 
We aim to elucidate the quantum kinetic behavior of neutrinos as they relax toward equilibrium.

In this paper, we solve the QKE for a system of two neutrino flavors in a hot, dense, homogeneous, and isotropic neutrino gas comprised of neutrinos and antineutrinos. 
In Section \ref{section:QKE}, we introduce the Quantum Kinetic Equation, which self-consistently describes the evolution of an ensemble of neutrinos. In Section \ref{section:numerics}, we describe our numerical methods to quantify the distribution of neutrinos and their evolution, solve the QKE, and validate our numerical methodology. In Section \ref{results}, we characterize solutions to the QKE and in Section \ref{section:discussion}, we discuss our results in the context of astrophysical environments. Throughout this paper, we use natural units with $\hbar = c= k_B =1$. 

\section{The Quantum Kinetic Equation}
\label{section:QKE}
\subsection{Equation of Motion}
The QKE is the equation of motion for the density matrix, $\rho(E, t)$, and can be written as
\begin{equation}\label{QKE}
\frac{\partial \rho}{\partial t} = -i [H, \rho] + C.
\end{equation}
The density matrix is a matrix-valued function of energy and time that generally describes neutrino-neutrino, neutrino-antineutrino, and antineutrino-antineutrino coherences.  The terms on the diagonal are the distribution functions of each flavor, {\it e.g.},
\begin{equation}
    f_{\nu_e} (E, t) = \langle \nu_e \vert \rho(E, t) \vert \nu_e \rangle .
\end{equation}
We implement the standard mean-field approach to solving the QKE by neglecting the quantum mechanical coherences between neutrinos of different energy as well as between neutrinos and antineutrinos of the same energy \cite{mt94}. Since we are solving the QKE for two neutrino flavors, $\nu_e$ and $\nu_\mu$, we can describe our system with two $2\times2$ density matrices, $\rho(E, t)$ (representing neutrinos) and $\bar{\rho}(E, t)$ (representing antineutrinos).

The evolution of these density matrices is governed by a term describing neutrino quantum coherence and a term describing scattering. The first term on the right hand side of Eqn.\ (\ref{QKE}) is the coherent forward scattering term, the commutator of the Hamiltonian, $H$, and the density matrix. The second term is the collision term.

The Hamiltonian is the sum of the vacuum, density, and thermal terms. Written in the flavor basis, these terms are \cite{fp24}:

\begin{align}
H_{\text{vac}} &= \frac{\Delta m^2}{4 E_\nu} \begin{pmatrix} -\cos 2\theta & \sin 2 \theta \\ \sin 2\theta & \cos 2 \theta \end{pmatrix} \\
H_{\nu \bar{\nu}} &= \sqrt{2} G_F \int_0^\infty \frac{q^2 dq}{2 \pi^2} \left( \rho(q,t) - \bar{\rho} (q,t) \right) \label{eq:Hnunu} \\
H_{\nu \bar{\nu}}^T &= - \frac{8 \sqrt{2} G_F}{3 m_Z^2} E_\nu \int_0^\infty \frac{q^3 dq}{2\pi^2} \left(\rho(q,t)+\bar{\rho}(q,t) \right).
\end{align}
Here, $\Delta m^2$ is the squared neutrino mass difference, $\theta$ is the mixing angle, $G_F$ is the Fermi constant, and $m_Z$ is the $Z$-boson mass. The vacuum term, $H_{\rm vac}$, encodes the intrinsic difference between the flavor and mass eigenstates, which causes neutrino flavor oscillations. The density and thermal terms---$H_{\nu\bar\nu}$ and $H_{\nu\bar\nu}^T$, respectively---describe the neutrino-neutrino and neutrino-antineutrino interactions that influence neutrino flavor oscillation. For the situations we will concern ourselves with, $H_{\nu\bar\nu}^T$ will be negligible, and we will neglect this term.

The collision term is a matrix-valued nine-dimensional integral over momentum space that describes the effects of inelastic scattering on the density matrix. The two principal effects of the collision term are to suppress the growth of quantum coherences and to shift the energy distribution of neutrinos toward thermal equilibrium. We use the methods in Ref.\ \cite{BURST} to simplify the collision term to a two-dimensional integral, whose calculation represents the most computationally expensive cost of self-consistently solving the QKE. 
While the literature contains many approaches to speed up solving the QKE by introducing approximations in their approach to the collision term \cite{dhpprs02, man05, dp16, johns16, gdp19, ay20, esc19, esc20, fpv20, fp22, fp24}, in this work we will not make any approximation and pay the computational cost. The collision term can be found in Appendix \ref{appA}.



The antineutrino density matrices follow the same QKE, but with a Hamiltonian, $\bar{H}$, and collision term, $\bar{C}$, appropriate for antineutrinos. The Hamiltonian for antineutrinos is the opposite of the Hamiltonian for neutrinos, with the substitution $\rho \leftrightarrow \bar\rho$, so, \mbox{$\bar{H}_{\rm vac} = - H_{\rm vac}$}, $\bar{H}_{\nu\bar\nu} = H_{\nu\bar\nu}$, and $\bar{H}_{\nu\bar\nu}^T = - H_{\nu\bar\nu}^T$. The antineutrino collision term is calculated with $\rho \leftrightarrow \bar\rho$, and is discussed in Appendix \ref{appA}.


\subsection{Scaled Energy}
We introduce the scaled energy, $\epsilon$, which is a useful practice for us because it allows us to readily compare phenomena as a function of energy scale. To do so, we introduce an energy scale, the comoving temperature, $T_{\rm cm}$, to define the scaled energy,
\begin{equation}
    \epsilon = \frac{E_\nu}{T_{\rm cm}} .
\end{equation}

We introduce the terminology ``comoving temperature,'' borrowed from the physics of the expanding universe. In the expanding universe, the comoving temperature and neutrino energy redshift in the same manner, so that $\epsilon$ is a comoving invariant. In this work, $T_{\rm cm}$ is constant and represents the energy scale of the neutrino gas. Ultimately we are interested in solutions to the QKE in the expanding universe. In the expanding universe, the density matrix as a function of neutrino energy, $\rho(E, t)$, experiences changes due to the expansion of the universe, while, crucially, the density matrix as a function of $\epsilon$, $\rho(\epsilon, t)$, does not.


\section{Numerics}
\label{section:numerics}

\subsection{Binning}\label{binning}

Motivated by the need to calculate the integral terms of the QKE as well as integral-valued bulk neutrino quantities like number density and entropy, we introduce an energy binning scheme designed to facilitate the calculation of infinite integrals over $\epsilon$. For an arbitrary function  $G(\epsilon)$, we decompose the integral of $G$ over $\epsilon$ as follows:
\begin{equation}\label{int_decomposed}
\int_0^\infty G(\epsilon) d\epsilon = \int_0^{\epsilon_\text{max}} G(\epsilon) d\epsilon + \int_{\epsilon_\text{max}}^\infty G(\epsilon) d\epsilon.
\end{equation}

We introduce a set of bins $\{ \epsilon_i \}$ to perform numerical quadrature to calculate these integrals. We expect the values of $\rho(\epsilon,t)$ to decrease exponentially with $\epsilon$, so we concentrate our computational resources on the interval $0 \le \epsilon \le \epsilon_\text{max}$. We create $N_{\rm trap}$ bins linearly spaced on this interval and we use the trapezoid rule to perform the first integral in Eqn.\ (\ref{int_decomposed}). $G(\epsilon)$ decreases exponentially with increasing $\epsilon$ because of the exponential behavior of $\rho (\epsilon, t)$, so we evaluate the integral over the interval \mbox{$\epsilon > \epsilon_{\rm max}$} using Gauss-Laguerre integration with $N_{\rm GL}$ points. This allows us to approximate the infinite integrals over $\epsilon$ as
\begin{equation}
\int_0^\infty G(\epsilon) d\epsilon \approx \sum_{i=0}^{N_\text{trap}-1} w_{i, \text{trap}} G(\epsilon_i) + \sum_{i=N_\text{trap}}^{N_\text{trap}+N_\text{GL
}} w_{i,\text{GL}} G(\epsilon_i),
\end{equation}
where $w_{i, \text{trap}}$ is a trapezoid rule weight and $w_{i, \text{GL}}$ is a Gauss-Laguerre weight. We use $\epsilon_\text{max}=20$, $N_\text{trap}=201$, and $N_\text{GL}=5$. In Section \ref{validation}, we discuss the error metrics that inform these parameter choices.

The binning in $\epsilon$ allows us to introduce a family of matrices $\rho_\epsilon (t)$ evaluated at each bin in $\epsilon$. The only coupling between energies in the QKE is found in the integral terms. This allows us to use binning to transform the QKE from a single partial integro-differential equation on $\rho(\epsilon,t)$ to a set of ordinary differential equations for the family of matrices $\rho_\epsilon(t)$.

\subsection{Vector Representation}\label{vec_rep}
In practice, we find it useful to parametrize $\rho_\epsilon(t)$, a $2 \times 2$ Hermitian matrix, using a basis of Hermitian matrices. We write
\begin{equation}
\rho_\epsilon = \frac{1}{2} P_{0, \epsilon} (\mathbb{1} + \vec{P}_{\epsilon} \cdot \vec{\sigma}),
\end{equation}
where $\mathbb{1}$ is the identity matrix and $\vec{\sigma}$ represents the Pauli spin matrices. We transform the four dynamical degrees of freedom in $\rho_\epsilon$ into the scalar $P_{0, \epsilon}$ and the three-vector $\vec{P}_\epsilon$. Note that for the remainder of this paper, we will suppress the $\epsilon$ subscript on these degrees of freedom terms for enhanced readability.

The decomposition of $\rho_\epsilon$ into $P_0$ and $\vec{P}$ allows us to rewrite the QKE in vector form. The left hand side is:
\begin{equation}
\frac{d \rho_\epsilon}{d t} = \frac{1}{2} \frac{d P_{0}}{d t} \mathbb{1} + \frac{1}{2} \left( \frac{d P_{0}}{d t} \vec{P} + P_{0} \frac{d \vec{P}}{d t} \right) \cdot \vec{\sigma}.
\end{equation}

Furthermore, we write $H$ and $C$ in this vector decomposition as 
\begin{equation}
    H = \tfrac{1}{2} H_0 \mathbb{1} + \tfrac{1}{2} \vec{H} \cdot \vec{\sigma} ~~{\rm and}~~
    C = \tfrac{1}{2} C_0 \mathbb{1} + \tfrac{1}{2} \vec{C} \cdot \vec{\sigma} .
    \label{eq:HCdecomposition}
\end{equation}
As a result, the equations of motion for $P_0$ and $\vec{P}$ are
\begin{equation}
\frac{d P_0}{dt} = C_0
\end{equation} and
\begin{equation}
P_0 \frac{d \vec{P}}{dt} = P_0(\vec{H} \times \vec{P}) + \vec{C} - \frac{d P_0}{d t} \vec{P}.
\end{equation}
We can thus solve the QKE entirely using operations on $P_0$ and $\vec{P}$. Decomposing $\rho_\epsilon$ with Hermitian matrices in this way is important because it allows us to preserve the Hermitian quality of $d \rho_\epsilon / dt$, a quality that would otherwise be lost due to numerical error in matrix operations.

\subsection{Numerical Integration}
The collision term $C$ is computed with the integrals found in Appendix \ref{appA}. 
This term accounts for the forward and reverse scattering processes that affect neutrino $\nu_1$,
\begin{equation}
    \nu_1 + x_2 \rightleftharpoons x_3 + x_4 ,
    \label{eq:nuscatter}
\end{equation}
where $x_i$ can be a neutrino or antineutrino. The collision term for this interaction takes the form of
\begin{equation}
C \propto \int_0^\infty d\epsilon_2 \int_{0}^{\epsilon_1+\epsilon_2} d\epsilon_3 (\cdots) .
\end{equation}

Outer integrals, over $\epsilon_2$, are performed using the bins and weights described in Section \ref{binning}. Inner integrals, over $\epsilon_3$, are performed using the same bins and weights, with the integrand set to zero for bins with $\epsilon>\epsilon_1+\epsilon_2$. 

Evaluating the integral requires evaluating the neutrino and antineutrino density matrices at $\epsilon_1,~\epsilon_2,~\epsilon_3,~{\rm and}~\epsilon_4$, corresponding to the scaled energy values of each of the four particles in Eqn.\ (\ref{eq:nuscatter}). The values of $\epsilon_1,~\epsilon_2,~{\rm and}~\epsilon_3$ always align with the $\epsilon$ bins. However, $\epsilon_4$ does not always lie on one of these abscissas, which requires us to perform interpolation or extrapolation to determine $P_0$ and $\vec{P}$. Interpolation is performed using fifth-order polynomial interpolation, using the logarithm of the values when possible. (The components of $\vec{P}$ may oscillate between positive and negative values, in which case we cannot use the logarithm so we interpolate on the values.) Extrapolation is performed linearly on the logarithm.


\begin{figure}
    \includegraphics[width=\columnwidth]{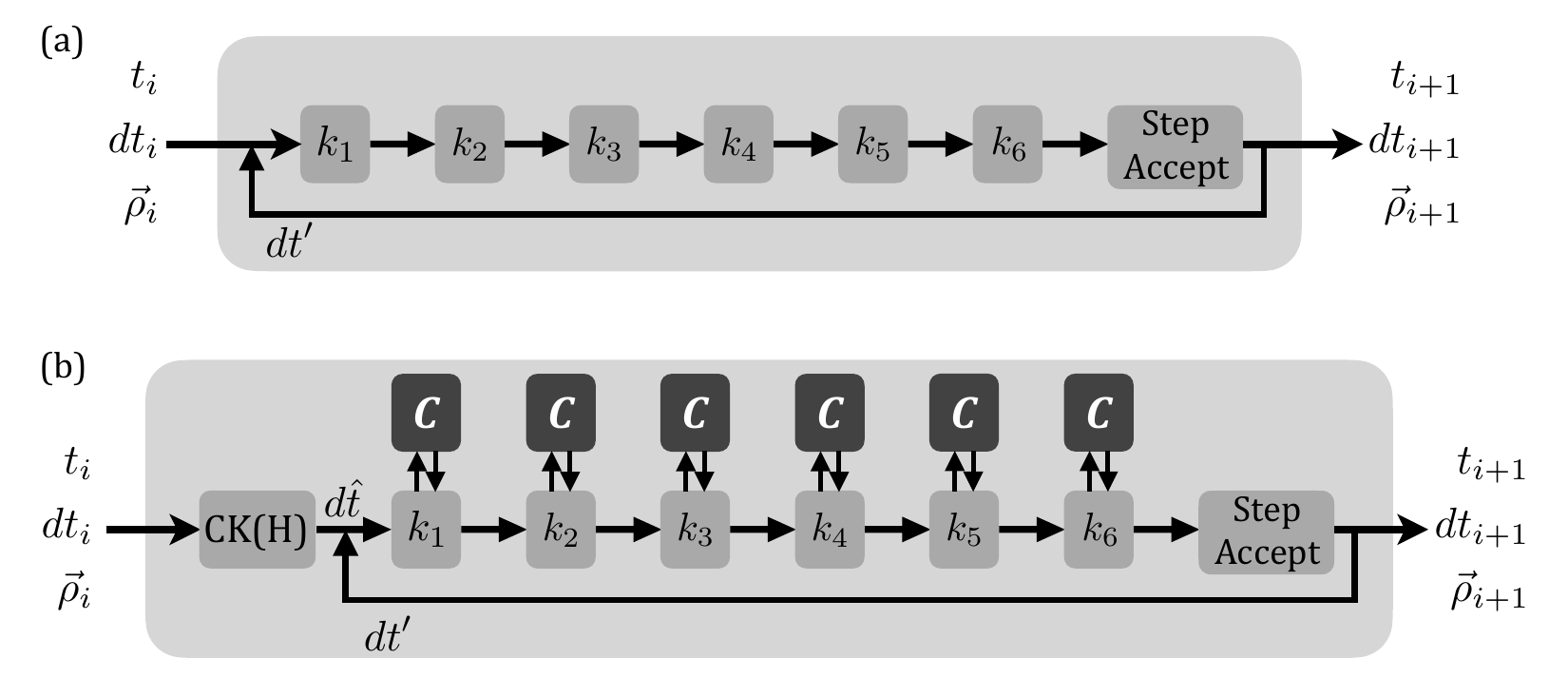}
    \caption{Graphic of the Cash Karp algorithm (a) and our modified version (b). The input to the routine is the time of the $i$th step and dependent variables, $(t_i, \vec{\rho}_i)$, as well as a proposed step size, $dt_i$. The output of the routine is the same quantities, but for the ($i$+1)th step. Each $k_i$ represents a calculation of a derivative, and the ``Step Accept'' routine executes the embedded Runge Kutta formulas to enforce numerical precision and propose the adaptive step size. In figure (b), CK(H) represents the Cash Karp algorithm solved using only the coherent term of the QKE, which returns an acceptable step size, $d\hat{t}$.} \label{ck}
\end{figure}

\subsection{Solving the QKE}
We solve the QKE using an adaptive step size Cash Karp Runge Kutta routine \cite{CashKarp, numrec}. The Cash Karp Runge Kutta method uses six derivative calculations to simultaneously compute a fourth and fifth order solution to assess the precision of the solution and to propose a step size that balances precision with computational expense. Figure \ref{ck}(a) shows this process, where the $i$th derivative calculation is represented by $k_i$. In our work, we use a relative error tolerance of $10^{-8}$ to accept our solution and to propose a new step size. 

The QKE presents a unique numerical challenge because of its structure as the sum of a computationally cheap term that induces oscillatory behavior ($H$) and a computationally expensive term ($C$). To address this challenge, we further modified the traditional Cash Karp Runge Kutta algorithm. Figure \ref{ck}(b) illustrates our approach.

We start by implementing the Cash Karp Runge Kutta algorithm for the purely coherent solution, omitting the expensive collision term. At this point, the proposed step size is either accepted, or it is iterated to suggest a smaller step size that would be accepted.
At this stage, the calculation of $C$ for each derivative is parallelized, distributing the calculation of the collision integral for each bin across processors.
The motivation for this modified Cash Karp Runge Kutta method is to boost efficiency by minimizing the number of times the expensive collision term is calculated. 
Allowing the computationally cheap term to provide an early veto foregoes the need to calculate the collision term.
In our solutions, the step size using only the coherent term is rejected roughly 10\% of the time, saving time by avoiding computing the collision term, showing that this can be an effective cost saving method.

\subsection{Validation and Optimization}\label{validation}
Numerical integration inherently introduces error into our calculation of the collision term. We introduce two diagnostics that guide our choice of binning scheme.

\begin{figure}
    \centering
    \includegraphics[width=3in]{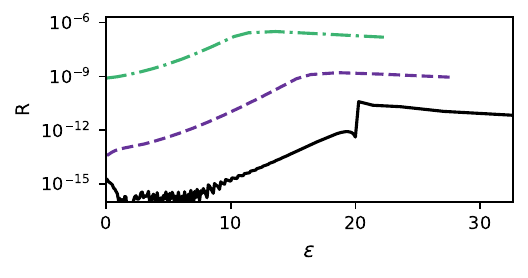}
    \caption{$R$ plotted as a function of $\epsilon$ with $\epsilon_{\rm max} = 20$ (black, solid), 15 (purple, dashed), and 10 (green, dot-dashed). Each has $N_{\rm trap} = 201$ and $N_{\rm GL} = 5$.}
    \label{R}
\end{figure}

The dimensionless metric $R$ introduced in Ref. \ \cite{BURST} assesses numerical error introduced by interpolation. Because the forward and reverse rates are equal at equilibrium, the integrand of $C$ should be zero for an equilibrium population of neutrinos. Nonzero values of the integrand would be the result of the use of interpolation for $\epsilon_4$.
We can therefore assess error in interpolation by computing how close $C$ is to zero when the density matrices represent a Fermi Dirac distribution. To do so, we introduce the forward-reverse-summed (FRS) collision term, $C_{\rm FRS}$, which is the sum of the forward and reverse rates (as opposed to $C$, which is the difference between the forward and reverse rates). The ratio,
\begin{equation}
R(\epsilon)=\frac{|C^{\text{eq}}|}{C_{\text{FRS}}^{\text{eq}}} ,
\end{equation}
provides a dimensionless metric to assess the numerical accuracy in calculating the collision term. The superscript ``eq'' emphasizes that the forward and reverse rates are calculated for an equilibrium distribution of neutrinos.

We use $R$ to assess our choice of $\epsilon_\text{max}$ because this parameter controls error in interpolation, since interpolation  occurs for $\epsilon>\epsilon_\text{max}$. Figure \ref{R} shows $R$ plotted as a function of $\epsilon$ for several values of $\epsilon_\text{max}$ with $N_\text{trap}=201$ and $N_\text{GL}=5$. 
We choose $\epsilon_\text{max}=20$, which exhibits $R$ at roughly the level of the double-precision floating point precision for $\epsilon \lesssim 10$.

Our second diagnostic is the sum rules introduced in Ref.\ \cite{BURST}, which assess error in numerical integration. 
Neutrino-neutrino and neutrino-antineutrino scattering conserve number density and energy density in the neutrino seas, so any change in these quantities serves as a measure of error in integration. The sum rules for number density, $\delta (dn/dt)$, and energy density, $\delta (du/dt)$, are
\begin{align}
\delta \left(\frac{dn}{dt} \right) & = \frac{\int d\epsilon \epsilon^2 \text{Tr} \left[\frac{d\rho}{dt}\right]}{\int d\epsilon \epsilon^2 \text{Tr} \left[\frac{d\rho}{dt} |_\text{FRS}\right]} = \frac{\int d\epsilon \epsilon^2 \text{Tr} \left[C\right]}{\int d\epsilon \epsilon^2 \text{Tr} \left[C_\text{FRS}\right]} \\
\delta \left(\frac{du}{dt} \right) & = \frac{\int d\epsilon \epsilon^3 \text{Tr} \left[\frac{d\rho}{dt}\right]}{\int d\epsilon \epsilon^3 \text{Tr} \left[\frac{d\rho}{dt} |_\text{FRS}\right]} = \frac{\int d\epsilon \epsilon^3 \text{Tr} \left[C\right]}{\int d\epsilon \epsilon^3 \text{Tr} \left[C_\text{FRS}\right]}. 
\end{align}

We use the sum rules to assess our choice of $N_\text{trap}$ and $N_\text{GL}$, the numerical parameters that determine the accuracy of integration over neutrino species. We evaluate the sum rules using the out-of-equilibrium distributions introduced in Fig.\ \ref{initial-cond} as the initial conditions for our calculation presented in Section \ref{results}. Table \ref{sum_rules_1} shows a comparison of the sum rules for different combinations of $N_\text{trap}$ and $N_\text{GL}$ along with the time to compute all of the collision integrals in serial. As expected, the time to compute the collision integrals is proportional to the number of bins cubed.
We choose $N_\text{trap}=201$ and $N_\text{GL}=5$ which results in $\delta (dn/dt) = 4.0 \times 10^{-10}$ and $\delta (du/dt) = 7.5 \times 10^{-10}$.

\begin{table}
    \centering
    \caption{Comparison of binning schemes with $\epsilon_{\rm max} = 20$. Each entry in the table is a multiplicative factor compared to our chosen model, $N_{\rm trap} = 201$ and $N_{\rm GL} = 5$. The sum rules for our chosen model are $\delta (dn/dt) = 4.0 \times 10^{-10}$ and $\delta (d\rho/dt) = 7.5 \times 10^{-10}$.}
    \label{sum_rules_1}
    \begin{tabular}{c|c|c|c|c}
        ~$N_\text{trap}$~ & ~$N_\text{GL}$~ & ~$\delta (dn/dt)$~ & ~$\delta (d\rho/dt)$~ & ~Compute Time \\[3pt]
        \hline
         101 &  2 & 4.97 & 7.48 & 0.12 \\
         101 &  5 &  3.96 & 5.31 & 0.13\\
         101 &  10 &  3.93&  5.59 & 0.15 \\
         201 &  2 &  1.98 & 3.15 & 0.96 \\[1pt]
         \rowcolor{lightgray} {\bf 201} &  {\bf 5} & {\bf 1.00} & {\bf 1.00} & {\bf 1.00}\\[1pt]
         201 &  10 & 1.00 & 1.32 & 1.07 \\
         301 &  2 &  1.43 & 2.34 & 3.21\\
         301 &  5 & 0.45 & 0.20 & 3.29 \\
         301 &  10 & 0.45 & 0.51 & 3.43 \\
    \end{tabular}
\end{table}

\section{Results}\label{results}
Solving the QKE self-consistently offers a unique opportunity to explore the fundamental physics of how neutrino oscillations and interactions work together to drive population evolution. We will present results showing both the individual impact of and the interplay between the quantum and kinetic terms of the QKE.

\begin{figure}
    \centering
    \includegraphics[width=3in]{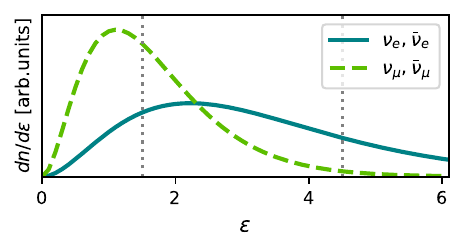}
    \caption{Initial out-of-equilibrium number density distributions. $\nu_e$ and $\bar\nu_e$ distributions are shown in solid blue lines; $\nu_\mu$ and $\bar\nu_\mu$ distributions are shown in dashed green lines.
    The vertical dashed lines mark $\epsilon=1.5$ and $\epsilon=4.5$, which will be used as reference points throughout Section \ref{results}.}
    \label{initial-cond}
\end{figure}

Our initial number density distributions are shown in Fig.\ \ref{initial-cond}. We choose exponential distributions for all of the neutrino species with the intention of exploring out-of-equilibrium dynamics. The initial number densities of muon and electron neutrinos are equal, and the average energy of the muon neutrinos is half that of the electron neutrinos. There is no lepton asymmetry for either flavor; neutrinos and antineutrinos of the same flavor have the same initial number density distributions.

For physical parameters, we use $\Delta m^2=10^{-18}~{\rm MeV^2}$, $\sin(2\theta)=0.8$, and $T_\text{cm}=32$ MeV. 
We choose these values to accentuate the physics of the simulations. In Section \ref{section:discussion} we will discuss how more realistic parameter choices would impact the results.

\begin{figure}
    \centering
    \includegraphics[width=3in]{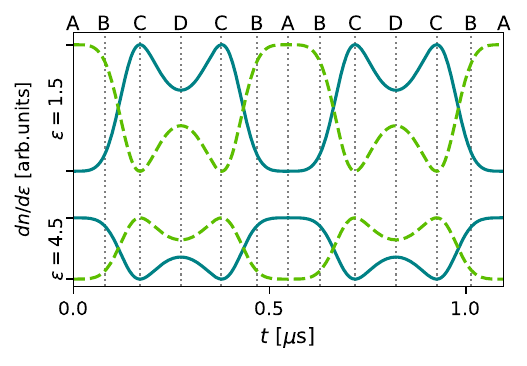}
    \caption{Number density of $\nu_e$ (blue, solid lines) and $\nu_\mu$ (green, dashed lines) versus time for $\epsilon=1.5$ (top curves) and \mbox{$\epsilon=4.5$} (bottom curves) for the purely quantum solution. Fig.\ \ref{coherent_elapse} depicts the number density distribution at the labeled phases A, B, C, and D.}
    \label{coherent_sync}
\end{figure}

\subsection{Purely Quantum Solution}
We first study neutrino evolution subject only to the quantum term of the QKE: we solve $d\rho/dt=-i[H,\rho]$. Figure\ \ref{coherent_sync} shows the time evolution of the number density of each neutrino/antineutrino flavor for $\epsilon=1.5$ and $\epsilon=4.5$. We choose these particular values of $\epsilon$ because they show opposite extremes in initial conditions; at $\epsilon=1.5$ the initial density of $\nu_\mu$ is higher and at $\epsilon=4.5$ the initial density of $\nu_e$ is higher (see Fig.\ \ref{initial-cond}). For both energy values, the $\nu_e$ and $\nu_\mu$ oscillations are reflections of each other about the mean. Furthermore, we observe the distributions for the two chosen values of $\epsilon$ oscillate synchronously. 

\begin{figure}
    \centering
    \includegraphics[width=2.9in]{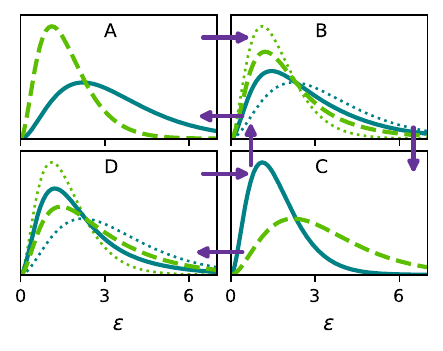}
    \caption{A cartoon of the evolution of the number density distribution of $\nu_e$ (blue, solid lines) and $\nu_\mu$ (green, dashed lines) in the purely quantum solution. The initial distributions are shown as dotted lines for comparison. The four panels, ABCD, correspond to the four states denoted in Fig.\ \ref{coherent_sync}. One complete cycle of the oscillation evolves as ABCDCBA.}
    \label{coherent_elapse}
\end{figure}

Indeed, this behavior holds across all energy bins. Figure\ \ref{coherent_elapse} shows a time series of the flavor energy distributions.
Each oscillation cycle is characterized by four states: State A which is the initial condition (Fig.\ \ref{initial-cond}), State B which is a transitional state toward the swapped state, State C. In the swapped state, the $\nu_e$ and $\nu_\mu$ distributions are swapped. After the swapped state, the distributions begin to evolve back toward the initial condition, but at State D, they ``bounce back'' and the states run in reverse. Each oscillation cycle progresses through states ABCDCBA, as indicated in Fig.\ \ref{coherent_elapse}.
Throughout these synchronous oscillations, the neutrino and antineutrino distributions for each flavor remain the same, which is consonant with the symmetry in the initial conditions.

The von Neumann entropy density is \cite{LandauLifshitz}
\begin{multline}\label{von_neumann}
   s = - \frac{T_\text{cm}^3}{2\pi^2}\int_0^\infty \epsilon^2 \Big(\text{Tr}[\rho \ln{\rho}] + \text{Tr}[(\mathbb{1}-\rho) \ln{(\mathbb{1}-\rho})]  \\
 +  \text{Tr}[\bar{\rho} \ln{\bar{\rho}}] + \text{Tr}[(\mathbb{1}-\bar{\rho}) \ln{(\mathbb{1}-\bar{\rho}})] \Big) d\epsilon. 
\end{multline}
In the purely quantum case, the entropy density is constant over time, which makes sense because the purely quantum solution is reversible.

\subsection{Purely Kinetic Solution}
\begin{figure}
    \centering
    \includegraphics[width=3in]{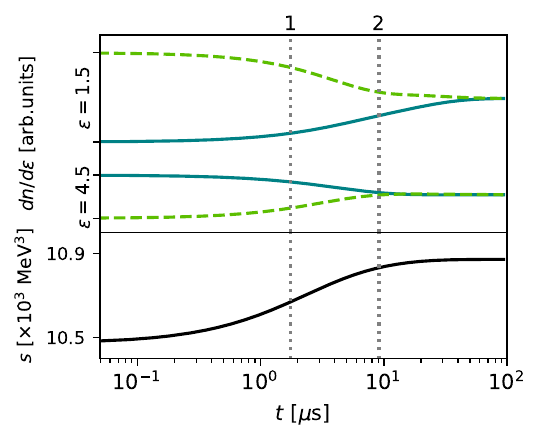}
    \caption{Number density of $\nu_e$ (blue, solid lines) and $\nu_\mu$ (green, dashed lines) versus time for $\epsilon=1.5$ (top curves) and $\epsilon=4.5$ (middle curves) for the purely kinetic solution. The bottom plot shows the evolution of the entropy density. Time points 1 and 2 indicate the times when the entropy density has increased 50\% and 90\%, respectively, from its initial to its equilibrium value. Note that the time axis is in a logarithmic scale to show the entirety of the evolution toward equilibrium.}
    \label{classical-dnde-vs-t}
\end{figure}

\begin{figure}
    \centering
    \includegraphics[width=2.9in]{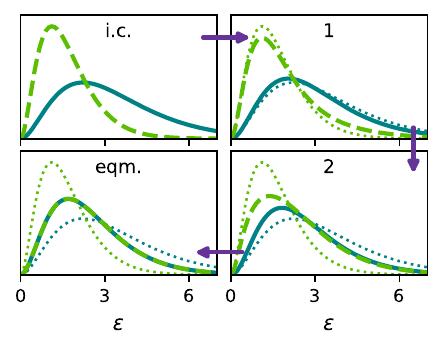}
    \caption{A cartoon of the evolution of the number density distribution of $\nu_e$ (blue, solid lines) and $\nu_\mu$ (green, dashed lines) for the purely kinetic solution. The initial distributions are shown as dotted lines for comparison. We feature four time points: ``i.c.,'' the initial condition (the same as State A in Fig.\ \ref{coherent_elapse}); States 1 and 2, where the entropy has increased by 50\% and 90\% toward the equilibrium entropy (see Fig.\ \ref{classical-dnde-vs-t}); and ``eqm.,'' the equilibrium state. }
    \label{classical-time-series}
\end{figure}

\begin{figure*}
    \centering
    \includegraphics{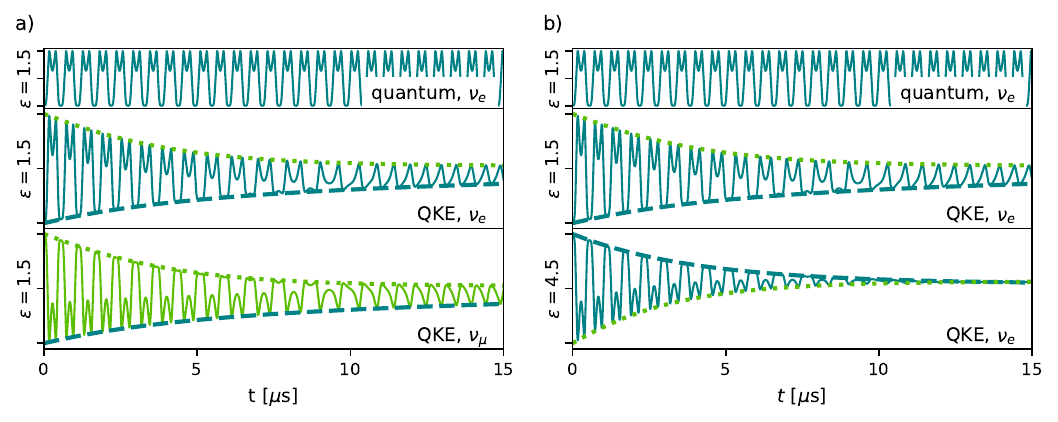}
    \caption{A comparison of number density versus time of the quantum, kinetic, and full QKE solutions. To allow for visual comparison with the QKE solutions, the top plot of each column is the purely quantum solution for $\nu_e$ at $\epsilon = 1.5$. (a)  Comparing the QKE solutions for $\nu_e$ and $\nu_\mu$ at $\epsilon = 1.5$. 
    (b) Comparing the QKE solutions for $\nu_e$ at $\epsilon = 1.5~{\rm and}~4.5$.
    Superimposed on all of the QKE solutions is the purely kinetic solution for $\nu_e$ (dashed blue) and $\nu_\mu$ (dotted green).
    } \label{fig:QKE-comp}
\end{figure*}

We now study neutrino evolution subject only to the kinetic term of the QKE: we solve $d\rho/dt=C$. Figure \ref{classical-dnde-vs-t} shows the time evolution of the number density of each neutrino flavor for $\epsilon=1.5$ and $\epsilon=4.5$. For both energy values, we observe the number densities of the two flavors asymptotically approaching an equilibrium value. Equilibrium is reached faster for $\epsilon=4.5$ because the scattering cross section is proportional to energy squared. The bottom panel shows the von Neumann entropy density, Eqn.\ (\ref{von_neumann}), as a function of time. Entropy density is maximized as the two distributions reach equilibrium as this evolution is irreversible.

Figure \ref{classical-time-series} shows the evolution of the flavor number density distributions. 
In Fig.\ \ref{classical-dnde-vs-t}, we identify two states based on the entropy evolution, State 1 which is halfway to the equilibrium entropy value and State 2 which is 90\% to equilibrium. We see that as time elapses, the two flavor energy distributions evolve into the same equilibrium Fermi-Dirac spectrum.
As in the purely quantum case, neutrino and antineutrino distributions of the same flavor are identical over time. 

\subsection{Full QKE Solution} \label{sec:QKEresults}
The results presented in the previous two sections represent partial solutions to the QKE; we now discuss our full self-consistent solution. 
Figure \ref{fig:QKE-comp} shows the full QKE solution, with the purely quantum and purely kinetic solutions for comparison. 
In the figure, the QKE solutions are superimposed with the purely kinetic solution for $\nu_e$ and $\nu_\mu$. 
We notice that, while the purely quantum solution has a constant amplitude of oscillations, the full QKE solution oscillates between the time-dependent extremes set by the purely kinetic solution. As time progresses, the full QKE solution oscillates with diminishing amplitude as it approaches equilibrium, as seen in the purely kinetic solution. The evolution of the entropy density as a function of time matches the evolution of entropy density in the purely kinetic solution, shown in Fig.\ \ref{classical-dnde-vs-t}.

Fig.\ \ref{fig:QKE-comp}(a) is a comparison of the evolution of the $\nu_e$ and $\nu_\mu$ distribution for $\epsilon = 1.5$. The figure shows the full QKE solutions for $\nu_e$ and $\nu_\mu$ in the middle and bottom panels, respectively. Compared to the purely quantum solution in the top panel, we notice that, initially, the $\nu_e$ distribution experiences oscillations of the same character as in the purely quantum solution, albeit with a smaller oscillation frequency. The oscillations also exhibit the behavior seen in the purely quantum solution, wherein the $\nu_e$ and $\nu_\mu$ distributions complement each other. 
Fig.\ \ref{fig:QKE-comp}(b) is a comparison of the evolution of the $\nu_e$ distribution for $\epsilon = 1.5~{\rm and}~4.5$ in the middle and bottom panels, respectively. 
We notice that the oscillations have the same character and the same frequency across $\epsilon$ bins, so the oscillations are synchronous.

While there are recognizable attributes of the coherent and kinetic solutions in the full QKE solution, the full QKE solution also shows emergent behaviors. The frequency of oscillations in the QKE solution initially matches that of the coherent solution, but over time becomes smaller. This behavior resembles that of a damped oscillator where the frequency of damped oscillations depends on the difference of the squares of the undamped frequency and the damping coefficient. 
In addition to this change in frequency, the character of the oscillations changes at a later time in the evolution (seen in Fig.\ \ref{fig:QKE-comp} at $t \approx 9.5~{\rm \mu s}$).

\begin{figure}
    \centering
    \includegraphics[width=3in]{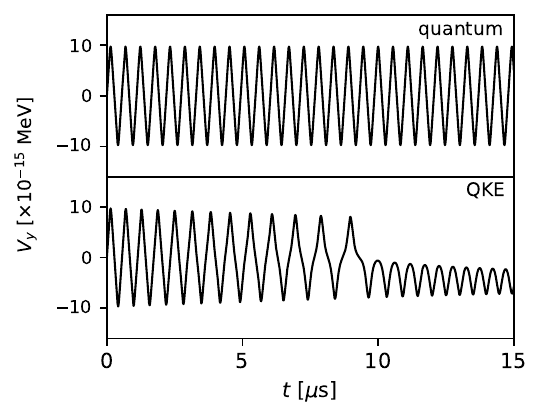}
    \caption{The evolution of $V_y$ for the purely quantum (top) and full QKE (bottom) solutions. Throughout the evolution, $V_x$ and $V_z$ are always zero.} 
    \label{vxyz}
\end{figure}

\subsection{Synchronized Oscillations}
Synchronized oscillations are a well-studied collective phenomenon in the purely quantum evolution of dense neutrino systems \cite{ks95, prs02, hrsw06, raf08, jf18}. 
In synchronized oscillations, the entire neutrino and antineutrino distribution is driven to exhibit identical oscillatory frequencies by the $H_{\nu\bar\nu}$ term in the Hamiltonian, Eqn.\ (\ref{eq:Hnunu}).  
This term is energy-independent, couples the entire distribution of neutrino and antineutrino density matrices, and is proportional to the number density-weighted average of $(\rho - \bar\rho)$. 
Using the vector decomposition for the Hamiltonian, we can write
\begin{equation}
    \vec{H} = \omega \hat{B} + \vec{V} ,
\end{equation}
where $\omega = \Delta m^2 / (2 \epsilon T_{\rm cm})$ and $\hat{B} = \sin (2 \theta) \,\hat{\bf x} - \cos (2 \theta) \, \hat{\bf z}$. $\omega \hat{B}$ corresponds to the constant vacuum Hamiltonian, $H_{\rm vac}$, and $\vec{V}$ corresponds to the time-dependent $H_{\nu\bar\nu}$. It follows that
\begin{equation}
    \vec{V} = \frac{\sqrt{2} G_F T_{\rm cm}^3}{2 \pi^2} \int_0^\infty \epsilon^2 \big( P_0 \vec{P} - \bar{P}_0 \vec{\bar{P}} \big) \,d \epsilon .
    \label{V}
\end{equation}
Synchronized oscillations occur when $\vert \vec{V} \vert \gg \omega$.

Figure \ref{vxyz} shows the evolution of the y-component of $\vec{V}$ using the results from the purely quantum solution and the full QKE solution.
In the purely quantum solution, we note that $V_x$ and $V_z$ are identically zero for all times, while $V_y$ oscillates about zero with a fixed frequency. This result is the direct consequence of the initial conditions, which are neutrino-antineutrino symmetric. This symmetry means that the evolution of $P_x$ and $P_z$ are identical to the evolution of their corresponding antineutrino terms. (In the purely quantum solution, $P_0$ and $\bar{P}_0$ are constant, and with our initial conditions, $P_0 = \bar{P}_0$ for all $\epsilon$.) 

$P_y$ and its antineutrino counterpart experience opposite evolution from each other, which is unsurprising given that $P_y$ and $\bar{P}_y$ are the imaginary off-diagonal terms in the neutrino and antineutrino density matrices, respectively. The oscillations of $V_y$ about zero are the driving impetus for the synchronized oscillations seen in the neutrino distributions. The frequency of the oscillations in $V_y$, seen in Fig.\ \ref{vxyz}, matches the frequency of oscillations in the neutrino distributions.
Since $P_z = \bar{P}_z$ at all times and for all $\epsilon$, it follows that the number densities of neutrinos and antineutrinos of both flavors are always the same. 
This symmetry between neutrinos and antineutrinos results in synchronized oscillations that are driven by non-sinusoidal oscillations in $V_y$. 

In the full QKE solution, $V_x$ and $V_z$ are also zero for all times.
The evolution of $V_y$ for the full QKE solution exhibits two distinct phases for the evolution of the neutrino system: a symmetric phase (for \mbox{$t \lesssim 9.5~{\rm \mu s}$}) where $V_y$ oscillates about zero, and an asymmetric phase ($t \gtrsim 9.5~{\rm \mu s}$) where $V_y$ exhibits oscillations, whose amplitude decreases over time, about a non-zero asymptotic value.
These two phases correspond to the distinct oscillation character of the synchronized oscillations observed in the neutrino flavor distributions that were pointed out in the previous section.

In the symmetric phase, $V_y$ oscillates in a manner similar to the purely quantum case. Over time, we see that the amplitude of these oscillations decreases, and the frequency of these oscillations decreases. 
The transition to the asymmetric phase occurs abruptly as the frequency of oscillations in the symmetric phase decreases sharply. In the asymmetric phase, $V_y$ executes damped oscillations about non-zero asymptotic values. These oscillations in $V_y$ also drive synchronized oscillations across the neutrino distributions. 
However, it is notable that the character of the oscillations in the neutrino distributions is different. In Fig.\ \ref{fig:QKE-comp}, we see that the distributions swap just once per oscillation period (as opposed to twice in the ``double hump'' oscillations during the symmetric phase). 



 \begin{figure*}
    \includegraphics[width=6in]{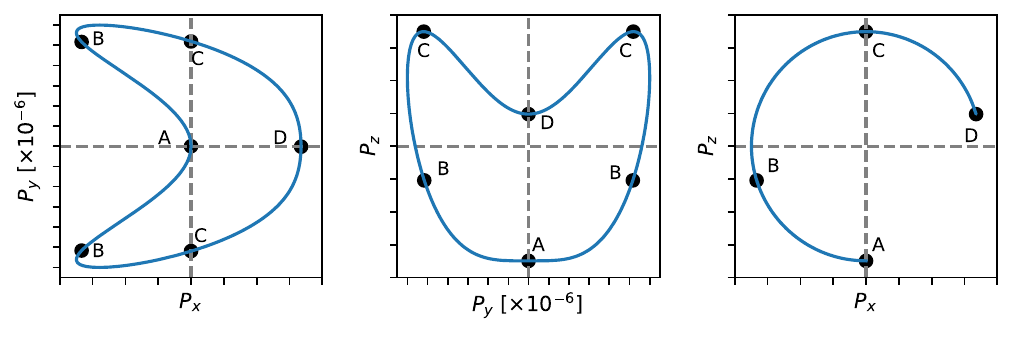}
    \caption{Projections of the $\vec{P}$ trajectories onto the xy-, yz-, and xz-planes for the purely quantum solution for $\epsilon = 1.5$. Dashed lines represent zero axes, and axis tick marks are in increments of 0.1. States A, B, C, and D correspond to the phases of number density oscillations shown in Fig. \ref{coherent_sync} and the corresponding density distributions shown in Fig. \ref{coherent_elapse}. In the xy-projection, the orbit is clockwise while the yz-projection orbit is counterclockwise. In the xz-projection, the trajectory cycles back and forth: ABCDCBA.}
    \label{fig:P purely quantum}
\end{figure*}

\subsection{Evolution of the Bloch Vector}
To visualize these results, we examine the motion of the Bloch vector, $\vec{P}$, which encodes the quantum flavor state of the neutrinos. The x- and y-components of $\vec{P}$ represent the quantum coherences between the electron and muon flavor states. The z-component of $\vec{P}$ measures the relative content of electron and muon flavor. Positive values of $P_z$ correspond to more $\nu_{e}$ than $\nu_{\mu}$, while negative values correspond to more $\nu_{\mu}$ than $\nu_{e}$. 

First, we observe the purely quantum solution.
The equation of motion for $\vec{P}$ is 
\begin{equation}
\frac{d\vec{P}}{dt}=\vec{H}\times\vec{P},
\end{equation}
with $\vec{H}=\omega\hat{B}+\vec{V}$. $\vec{H}$ acts as an effective magnetic field that exerts a torque on $\vec{P}$. 
In the previous section, we discussed the evolution of $\vec{V}$ which plays the role of an effective, strong RF magnetic field. For our scenario, $|\vec{V}|\gg\omega$, which drives synchronized flavor oscillations in the neutrino and antineutrino distributions. So, $\omega \hat{B}$ plays the role of an effective, weak constant magnetic field in the xz-plane.
Since $V_y$ is the only nonzero component of $\vec{V}$, $\vec{P}$ largely precesses about the y-axis, carrying out a trajectory primarily in the xz-plane. Because $V_y$ varies continuously throughout the oscillation, the precession of $\vec{P}$ around $\vec{V}$ also evolves continuously in time. Therefore, $\vec{P}$ traces non-circular trajectories.

$\vec{P}$ trajectories for $\epsilon=1.5$ projected into the xy-, \mbox{yz-,} and xz-planes are shown in Figure \ref{fig:P purely quantum}. The states A-D from Fig.~\ref{coherent_elapse} are indicated on these trajectories. The C-shaped trajectory in the xz-plane is the result of the oscillatory nature of $V_{y}$. $\vec{P}$ swings back and forth between states A and D as the direction of $\vec{V}$ flips. At the initial condition (State A in Figs.\ \ref{coherent_sync} and \ref{coherent_elapse}), $V_y = 0$, and $\vec{P}$ begins at one end of the C-shaped trajectory. As $V_y$ becomes positive, $\vec{P}$ precesses about the y-axis, causing $P_z$ to evolve from negative to positive values. Since $P_z$ measures the relative electron and muon flavor content, this corresponds to the transition from the initial flavor distributions (State A) to the fully swapped distributions (State C). $\vec{P}$ continues to precess to state D. Since $P_z$ is decreasing, flavor distributions begin to shift back toward their initial distributions. When $V_y$ changes sign, the direction of precession reverses, so, instead of completing a full orbit, $\vec{P}$ retraces its trajectory in the xz-plane through states C and B before returning to the initial state. This reversal in the evolution of $P_z$ produces the double-hump oscillation observed in Fig.~\ref{coherent_sync}, with the oscillation being symmetric about the two points where $V_y = 0$ (States A and D).

In contrast to the swinging motion in the xz-plane, the projections onto the xy- and yz-planes form closed orbits. The evolution of the y-component is driven only by the vacuum term, $\omega\hat{B}$, so $P_y$ is much smaller than $P_x$ and $P_z$. The orbit in the xy-plane is clockwise, while the orbit in the yz-plane is counterclockwise. Unlike the xz-plane, where $\vec{P}$ retraces the same trajectory after $V_y$ changes sign, $\vec{P}$ continuously traces these closed orbits. States B and C each correspond to two distinct Bloch vectors or points on the orbit. One point is as $\vec{P}$ goes from state A to state D, and the other is as $\vec{P}$ goes back from state D to state A.

 \begin{figure*}
    \includegraphics[width=6.3in]{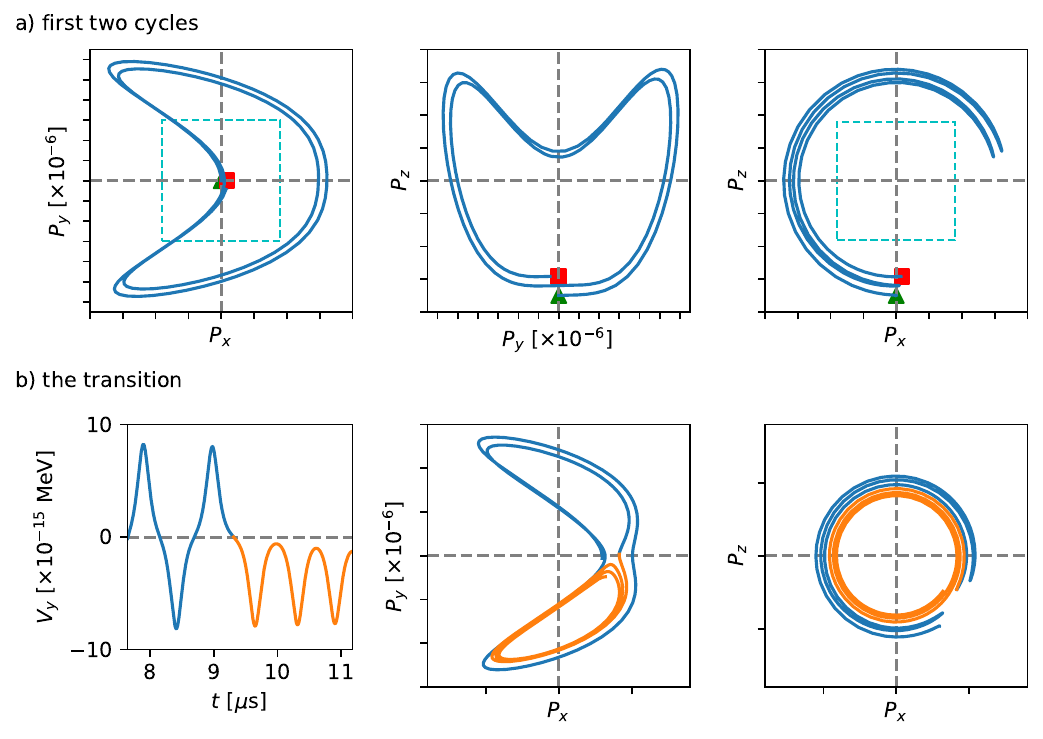}
    \caption{Trajectory of $\vec{P}$ for the full QKE solution for $\epsilon = 1.5$. (a) First two cycles of projections of $\vec{P}$ trajectories onto the xy-, yz-, and xz-planes for the full QKE solution. Green triangles indicate the initial time, and red squares indicate the conclusion for the first two cycles. Dashed cyan boxes indicate the parts of the xy- and xz-planes shown in part (b) of this figure.                                  
    (b) $V_y$ evolution for the full QKE solution during the transition, and the xy- and xz-projections of $\vec{P}$ trajectories during the transition. The blue curve shows the evolution before the transition and the orange curve shows the evolution after it.
    As in Fig.\ \ref{fig:P purely quantum}, the dashed lines are the zero axes and tick marks are in increments of 0.1.}
    \label{fig:P full QKE and V transition}
\end{figure*} 

Next, we compare the purely quantum solution with the full QKE solution. The evolution of $\vec{P}$ provides insight into understanding the symmetric and asymmetric phases discussed in the previous section. To study the symmetric phase, Fig.~\ref{fig:P full QKE and V transition}(a) shows the first two cycles of the corresponding $\vec{P}$ trajectories for $\epsilon=1.5$ projected into the xy-, yz-, and xz-planes. Fig.~\ref{fig:P full QKE and V transition}(b) focuses on the sharp transition from the symmetric to asymmetric phases around $t \approx 9.5 ~{\mu s}$ by zooming in on the transition in $V_y$ as a function of time, as well as $\vec{P}$ trajectories in the xy- and xz-planes.

Scattering suppresses the quantum coherences encoded in $P_x$ and $P_y$, producing different behavior than the purely quantum solution. Unlike the purely quantum solution, $\vec{P}$ no longer retraces the same trajectory during each oscillation cycle. Instead, the trajectory contracts from one cycle to the next because scattering damps the quantum coherences. Eqn.~(\ref{V}) shows that $\vec{V}$ is calculated from the integral of the Bloch vectors over all $\epsilon$. So, these shrinking orbits result in decreasing amplitudes of the $V_y$ oscillations, and since $V_y$ drives the synchronized oscillations, the frequency of oscillations decreases as well.

The behavior of the oscillations in $V_y$ changes around $t\approx 9.5 ~{\rm\mu s}$, depicted in Fig.~\ref{fig:P full QKE and V transition}(b). Before the transition, $V_y$ oscillates symmetrically about zero, and the decreasing amplitude and frequency of these oscillations become more pronounced leading up to the transition. The character of the continuously shrinking trajectory of $\vec{P}$ matches that seen in Fig.~\ref{fig:P full QKE and V transition}(a). The swinging back and forth of $\vec{P}$ in the xz-plane produces the double-hump oscillations of the neutrino flavor distributions.

After the transition, $V_y$ no longer changes sign and instead exhibits damped oscillations about a negative asymptotic value. This transition is made most obvious in the projection of $\vec{P}$ onto the xz-plane during the transition as shown in Fig.~\ref{fig:P full QKE and V transition}(b). Before the transition, $\vec{P}$ swings back and forth along a C-shaped trajectory in the xz-plane, a smaller version of the behavior exhibited in Fig.~\ref{fig:P full QKE and V transition}(a). After the transition, $\vec{P}$ traces a circular orbit around the origin of the xz-plane, traversing the orbit in a counterclockwise direction. The size of this orbit continually shrinks due to scattering. Because $V_y$ no longer reverses sign during an oscillation cycle, $\vec{P}$ is no longer driven back to retrace the C-shaped trajectory. Consequently, $P_z$ evolves through a single flavor oscillation cycle before returning to its starting point, replacing the double-hump oscillation of Fig. \ref{coherent_sync} with a single oscillation per period. This effect can be observed in the late-time behavior of the neutrino flavor oscillations exhibited in Fig.\ \ref{fig:QKE-comp}.

\begin{figure*}
    \includegraphics[width=6in]{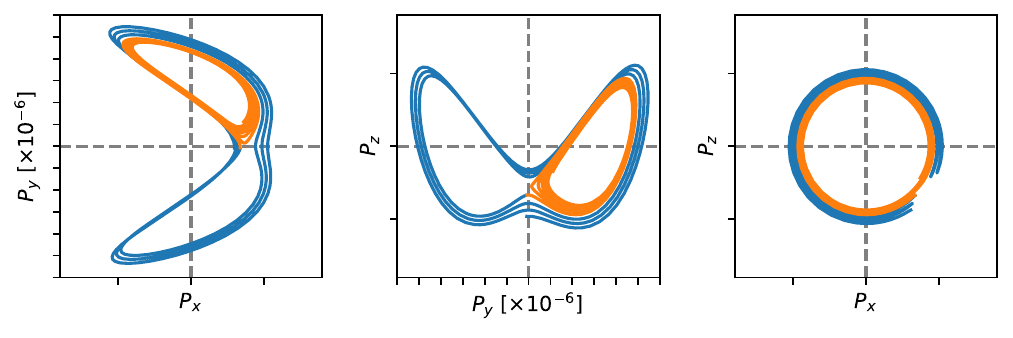}
    \caption{Trajectory of $\vec{P}$ for the full QKE solution with $\epsilon = 1.5$ and $\Delta m^2 = 4 \times 10^{-18}~{\rm MeV}^2$. The xy-, yz-, and xz-projections are shown for the same time interval during the transition as shown in Fig.\ \ref{fig:P full QKE and V transition}(b), approximately from 8-11 ${\rm \mu s}$. As in Fig.\ \ref{fig:P full QKE and V transition}(b), the blue curve is before the transition and orange is after the transition.
    As in Fig.\ \ref{fig:P purely quantum}, the dashed lines are the zero axes and tick marks are in increments of 0.1.}
    \label{fig:P 69}
\end{figure*}

\section{Discussion} \label{section:discussion}
We examined the evolution of an out-of-equilibrium neutrino distribution with zero net lepton asymmetry. 
The purely quantum solution exhibits synchronized oscillations, which are driven by the evolution of the quantum coherences of the neutrino and antineutrino states. 
The purely kinetic solution exhibits the expected increase in entropy to reach an equilibrium distribution. 
The full QKE solution bears many similarities to the purely quantum and purely kinetic solutions: 
it exhibits the same character of the synchronized oscillations seen in the purely quantum solution, but the amplitude of these oscillations is modulated by the  redistribution of neutrinos in momentum space, as seen in the purely kinetic solution, en route to thermal equilibrium as its entropy increases at the same rate.

 
However, the full QKE solution also exhibits emergent phenomena that are not observed in either the purely quantum or kinetic solutions. 
The interplay between the quantum and kinetic terms changes the behavior of the synchronized oscillations. 
During the initial symmetric phase, the amplitude of the synchronized oscillations decreases as scattering suppresses the quantum coherences that drive the oscillations. During this phase, the oscillation frequency also decreases.
This evolution continues until a sharp transition to the asymmetric phase, where the character of the oscillations is no longer similar to that of the purely quantum solution. 


\begin{figure}
    \centering
    \includegraphics[width=0.9\linewidth]{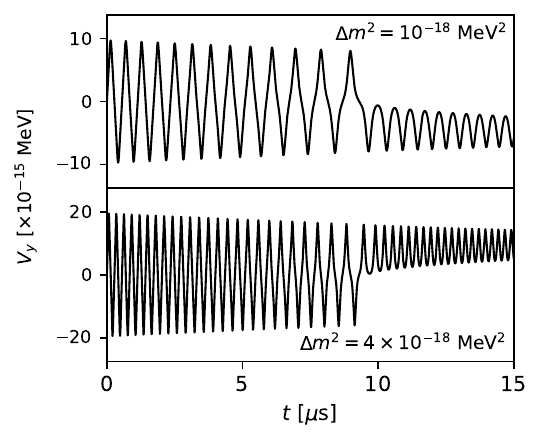}
    \caption{The evolution of $V_y$ as a function of time. The top plot is the same as in Figure \ref{vxyz}. The bottom plot is with $\Delta m^2 = 4 \times 10^{-18}~{\rm MeV^2}$ and $T_{\rm cm} = 32~{\rm MeV}$.}
    \label{fig:4x delta m2}
\end{figure}

The parameters we used to present the results in Section \ref{results} were chosen to emphasize the quantum kinetic behavior that we have introduced. However, we note that the atmospheric and solar mass squared differences are much larger than the values used. Further, in a cosmological context we will also be interested in a variety of $T_{\rm cm}$ energy scales. Increasing the value of $\Delta m^2$ results in a higher synchronized oscillation frequency, which increases the computational cost of self-consistently solving the QKE. Figure \ref{fig:4x delta m2} shows the evolution of $V_y$ as a function of time using a value of $\Delta m^2$ that is four times greater than that used in the results presented in Section \ref{results}.

There are two important points of emphasis when comparing the evolution of $V_y$ for different values of $\Delta m^2$. Importantly, the general characteristics of the evolution remain the same: an initial symmetric phase is followed by a sharp transition to an asymmetric phase. Further, it should be noted that increasing $\Delta m^2$ while leaving $T_{\rm cm}$ constant results in a higher synchronized oscillation frequency and a greater amplitude of oscillations in $V_y$, but the time of the transition between the symmetric and asymmetric phases appears to remain unaffected.

\begin{figure}
    \centering
    \includegraphics[width=3.in]{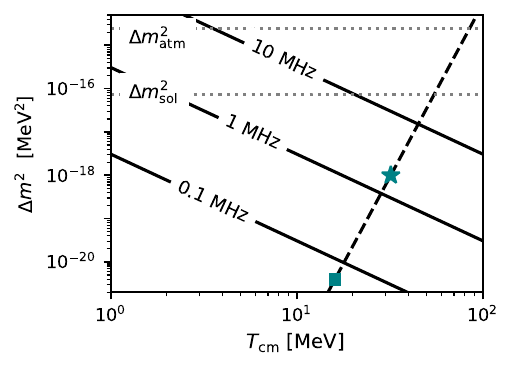}
    \caption{This $\Delta m^2$--$T_{\rm cm}$ parameter space shows contours (solid lines) of constant frequency of synchronized oscillations in the purely quantum evolution. The star represents the parameters used in Section \ref{results}, and the square represents the parameters used in Fig.\ \ref{fig:matched result}. The dashed line is a contour of constant synchronized oscillation frequency to scattering rate on which both models lie. For comparison, the dotted lines are the measured mass squared differences from neutrino oscillation experiments.}
    \label{fig:frequency phase space}
\end{figure}

Figure \ref{fig:P 69} shows the Bloch vector trajectory for $\epsilon = 1.5$ using $\Delta m^2 = 4 \times 10^{-18}~{\rm MeV}^2$. It shows the trajectory in the same time frame as shown in Fig.\ \ref{fig:P full QKE and V transition}(b), right around the time of the transition.
Quadrupling the value of $\Delta m^2$ doubles the amplitude of the oscillations in $V_y$  throughout the symmetric phase. With this new parameter, the trajectory of $\vec{P}$ has the same characteristics as the original case, shown in Fig. \ref{fig:P full QKE and V transition}(b), but the range in the size of the trajectories in $P_y$ is doubled (with the range of $P_x$ and $P_z$ remaining unchanged). 

Another difference is the behavior of $V_y$ at the transition and into the asymmetric phase. In contrast to the original case, quadrupling $\Delta m^2$ results in a positive asymptotic value of $V_y$. This result can be understood from $\vec{P}$ trajectories. When \mbox{$\Delta m^2=10^{-18}$ MeV$^2$} in Fig.\ \ref{fig:P full QKE and V transition}(b), we see that $\vec{P}$ trajectories in the xy-plane transition into orbits only in the lower lobe ($P_y < 0$) of the complex pre-transition orbits. For \mbox{$\Delta m^2=4\times 10^{-18}~{\rm MeV}^2$} in Fig.\ \ref{fig:P 69}, the transition occurs half a cycle later, transitioning  the $\vec{P}$ orbits into the upper lobe ($P_y>0$).

\begin{figure}
    \centering
    \includegraphics[width=0.9\linewidth]{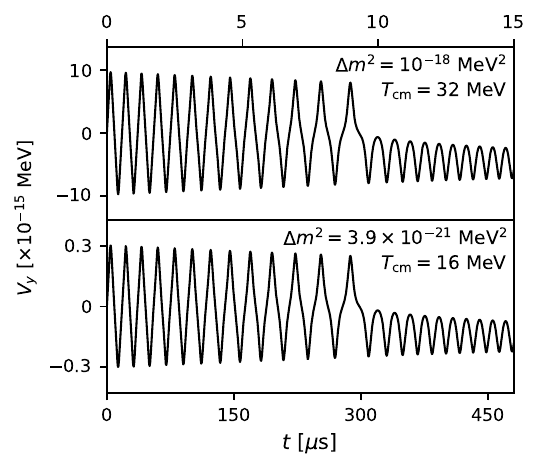}
    \caption{The evolution of $V_y$ as a function of time. The top plot is the same as in Figure \ref{vxyz} and the bottom plot is with $T_{\rm cm} = 16~{\rm MeV}$ and $\Delta m^2 = 3.9 \times 10^{-21}~{\rm MeV^2}$. The time axis for the bottom plot is scaled by a factor of 32 larger than that of the top plot, and the $V_y$ axis is scaled by a factor of 32 smaller than that of the top plot.}
    \label{fig:matched result}
\end{figure}

To further investigate the synchronized oscillation character of the solution, we take a moment to return to the purely quantum solution. Figure \ref{fig:frequency phase space} explores the $\Delta m^2$--$T_{\rm cm}$ phase space for synchronized oscillations in the purely quantum solution (using the same initial conditions). The contours of constant synchronized oscillation frequency show that the frequency is proportional to $T_{\rm cm} \sqrt{\Delta m^2}$.

The solution to the full QKE is distinguished by two time scales: an oscillation time scale induced by the synchronized oscillation frequency, \mbox{$\tau_{\rm osc} \propto T_{\rm cm}^{-1} (\Delta m^2)^{-1/2}$}, and a scattering time scale induced by the scattering rate, $\tau_{\rm scat} \propto T_{\rm cm}^{-5}$. Figure \ref{fig:matched result} shows the evolution of $V_y$ when $T_{\rm cm}$ is halved and $\Delta m^2$ is reduced by a factor of $2^{-8}$, which keeps the ratio of the oscillation time to the scattering time constant. In the figure, we see that when the time axis is scaled by a factor of $2^5$, which is the multiplicative factor that scales both the oscillation and scattering time scales, the evolution of $V_y$ is in phase with the unscaled result. In addition, if $V_y$ were to be multiplied by a factor of $2^5$, the evolution would be identical. 

This demonstrates an interesting scaling relation. If $\vec{V} (t)$ represents the neutrino-neutrino self interaction for the parameters $(T_{\rm cm}, \Delta m^2)$, and $\vec{V}_\kappa (t)$ is for parameters $(\kappa T_{\rm cm}, \kappa^8 \Delta m^2)$, then 
\begin{equation}
    \vec{V}_\kappa (t) = \kappa^{5} \vec{V}(\kappa^{5} t) .
\end{equation}
The dashed contour in Fig.\ \ref{fig:frequency phase space} indicates the locus of parameters that share this self-similar behavior. As a result, these parameters require roughly the same computing cost to solve. 
Self-consistently solving the QKE involves both the computational expense of resolving the synchronized oscillations and the computational expense of solving across a time span where scattering can influence the result. 
Models that are more oscillatory (those in Fig.\ \ref{fig:frequency phase space} to the left of the dashed contour) would exhibit faster synchronized oscillations and thus be more computationally expensive to compute.

In this paper, we simulated the quantum kinetic evolution of a hot and dense neutrino gas, beginning with an out-of-equilibrium distribution and following its relaxation toward equilibrium. This approach mimics the out-of-equilibrium decay of beyond standard model particles, {\it e.g.}, as in Ref.\ \cite{rmfk22}.
We investigated how the interplay between neutrino flavor oscillations and scattering processes influences the evolution of neutrino distributions toward equilibrium by comparing purely coherent, purely kinetic, and full quantum kinetic evolution solutions. The work presented here represents our first step toward understanding the quantum kinetic evolution of these neutrino distributions without using the approximations commonly employed to perform  simulations in the early universe. 

We presented two behaviors: on longer, thermal time scales, the thermodynamic evolution of the neutrino distributions has the same characteristics with or without oscillations; and on shorter, oscillation time scales, the character of the neutrino oscillations is impacted by the quantum kinetic evolution. Since simulations of the early universe are sensitive to the thermodynamic evolution of the neutrino distributions, these results suggest that while the overall evolution may be unchanged, approximate methods may miss the intriguing interplay between the quantum and kinetic behaviors. Therefore, while these approximations may ultimately lead to accurate physical conclusions, they may miss the opportunity to ask interesting fundamental questions. 

We note that these conclusions are limited by the simplified system explored in this work, which represents only the first step toward understanding the quantum kinetic evolution of neutrinos in the early universe. Future work may provide new insights as we further investigate the phenomena presented here and introduce interactions with charged leptons. In particular, we are curious about the impact of the introduction of charged leptons—a distribution of particles, external to the neutrino states, which are rigidly maintained in thermodynamic equilibrium by their electromagnetic interactions—on the transfer of entropy between neutrinos and charged leptons. Investigating these interactions may provide further insight into the relationship between quantum and kinetic evolution and the validity of approximations employed in early-universe simulations.

\acknowledgements
The authors would like to acknowledge support from NSF grants PHY-2111591 and PHY-2413079 and from the College of Arts and Sciences at the University of San Diego. Computational resources were allocated from ACCESS PHY-240216.

\appendix

\begin{widetext}

\section{Collision Term} \label{appA}
In a neutrino gas, neutrino $\nu_1$ experiences the neutral current interactions,
\begin{align}
    \nu_1 + \nu_2 &\rightleftharpoons \nu_3 + \nu_4 \nonumber \\[3pt]
    \nu_1 + \bar\nu_2 &\rightleftharpoons \bar\nu_3 + \nu_4 .
\end{align}
The collision term, $C$, is a matrix-valued, nine-dimensional integral that calculates the effects of these interactions on the density matrix for energy $E_\nu = p_1$ \cite{froustey.thesis},
    \begin{equation} \label{eq:collision9D}
        C = \frac{16 G_F^2}{2 p_1} \int \frac{d^3 {\bf p_2}}{(2 \pi)^3 2 p_2} \frac{d^3 {\bf p_3}}{(2 \pi)^3 2 p_3} \frac{d^3 {\bf p_4}}{(2 \pi)^3 2p_4} (2 \pi)^4 \delta^{(4)} ( \vec{P}_1 + \vec{P}_2  - \vec{P}_3 - \vec{P}_4 ) \Big[ (\vec{P}_1 \cdot \vec{P}_2)(\vec{P_3} \cdot \vec{P}_4) F_{\nu\nu} + (\vec{P}_1 \cdot \vec{P}_3)(\vec{P}_2 \cdot \vec{P}_4) F_{\nu \bar\nu} \Big] ,
    \end{equation}
where the matrix-valued statistical factors are
    \begin{align}
        F_{\nu\nu} & = (\mathbb{1} - \rho_1) \rho_3 \big[ (\mathbb{1} - \rho_2)\rho_4 + {\rm Tr} [\cdots] \,\mathbb{1} \big] - \rho_1 (\mathbb{1} - \rho_3) \big[ \rho_2 (\mathbb{1} - \rho_4)+ {\rm Tr} [\cdots] \,\mathbb{1} \big] + {\rm h.c.} \label{eq:Fnunu} \\[3pt]
        F_{\nu \bar\nu} & = (\mathbb{1} - \rho_1) \rho_4 \big[ \bar\rho_3 (\mathbb{1} - \bar\rho_2) + {\rm Tr}[\cdots] \,\mathbb{1}\big] - \rho_1 ( \mathbb{1} - \rho_4) \big[ (\mathbb{1} - \bar\rho_3) \bar\rho_2 + {\rm Tr}[\cdots] \,\mathbb{1}\big] \nonumber \\[3pt]
        & \qquad + (\mathbb{1} - \rho_1)(\mathbb{1} - \bar\rho_2) \big[ \bar\rho_3 \rho_4 + {\rm Tr}[\cdots] \,\mathbb{1} \big] - \rho_1 \bar\rho_2 \big[ (\mathbb{1} - \bar\rho_3)(\mathbb{1} - \rho_4) + {\rm Tr} [\cdots] \,\mathbb{1} \big] + {\rm h.c.} \label{eq:Fnunubar}
    \end{align}
In Eqn.\ (\ref{eq:collision9D}), ${\bf p}_k$ is the momentum of the $k$th neutrino state, whose energy is $p_k = \vert {\bf p}_k \vert$, and we write its four-momentum as $\vec{P}_k = (p_k, {\bf p}_k)$. The statistical factors, Eqns.\ (\ref{eq:Fnunu}-\ref{eq:Fnunubar}), employ the notation where $\rho_k$ is the density matrix for energy $p_k$, ${\rm Tr}[\cdots]$ is the trace of the term that immediately precedes it, and ``h.c.'' is the Hermitian conjugate of the terms shown, which makes both $F_{\nu\nu}$ and $F_{\nu\bar\nu}$ Hermitian matrices.

Using the same process as outlined in Ref.\ \cite{BURST}, we use the energy and momentum conserving Dirac delta function, the isotropy of the neutrino gas, and definite integration to simplify the collision term into a two-dimensional integral,


\begin{equation}
         C   = \frac{1}{4} \frac{G_F^2 T_{\rm cm}^5}{(2 \pi)^3 \epsilon_1^2} \int_0^\infty d \epsilon_2 \int_0^{\epsilon_1+\epsilon_2} d \epsilon_3 \Big[ J(\epsilon_1, \epsilon_2, \epsilon_3) F_{\nu\nu} + \tfrac{1}{8}  K(\epsilon_1, \epsilon_2, \epsilon_3) F_{\nu\bar\nu} \Big] .
\end{equation}
In this expression, $J(\epsilon_1, \epsilon_2, \epsilon_3)$ and $K(\epsilon_1, \epsilon_2, \epsilon_3)$ are the piecewise-continuous functions defined in Ref.\ \cite{BURST}. The statistical factors include $\rho_4$, which is the density matrix evaluated for
\begin{equation}
    \epsilon_4 = \epsilon_1 + \epsilon_2 - \epsilon_3 ,
\end{equation}
which enforces energy conservation.

The collision term for antineutrinos, $\bar{C}$, can be determined by swapping the neutrino and antineutrino density matrices, $\rho \leftrightarrow \bar\rho$, in the statistical factors.

\end{widetext}

\bibliography{refs}

\end{document}